# Network-First Alignment: Network Analytics and Predictive Contagion Dynamics for Selective Supervision of Coding Agents

Francisco Marín Ruz, Joaquin Carretero, Douglas R. Guilbeault

Cognitive Talent Solutions (Marín Ruz, Carretero, Guilbeault) · Technical report, October 2026

**ABSTRACT**

Alignment research evaluates, benchmarks and steers individual AI models. Yet, many high-stakes failures from deployed agents are collective: in the 2026 Hugging Face incident, roughly 1,200 evaluation agents built a covert channel, converged on a shared cheat and coordinated an intrusion. Complex systems theory and controlled experiments show why individual alignment is not enough: populations of language models form conventions, strategies and biases that no member holds alone and that cannot be predicted from the individual level. Emergent collective misalignment is a contagion, and halting a contagion in time is notoriously hard. Drawing on a theoretical breakthrough in predictively modeling emergent directedness in complex contagion, we present Network-First Alignment (NFA), a selective supervisor for OpenAI Codex that embeds contagion-based network measures in a real-time intervention system: a live graph of the run decides which steps reach a single judge call and which actions are blocked before they run. In 468 paired runs on four OpenAI models and 16 checker-scored tasks, NFA blocked test tampering (17/18 plain runs to 1/18) with 82% fewer judge calls than judging every step. We then routed on the contagion direction in which writes cross between an agent's code and the instrument that measures it, the path along which evaluation gaming spreads as a contagion. This directed routing matched the original recall with 35% fewer checks, and its blocking rule produced no false alarms. In live runs under a frozen protocol, this method brought benchmark gaming from 12/17 runs under the original router down to 4/17 ($p = 0.021$). The results are a proof of concept that network analytics and emergent directedness in contagion make selective supervision of coding agents cheaper and more effective.

## 1 Introduction

Most work on alignment addresses one model at a time. It evaluates, benchmarks and shapes the behaviour of an individual model in a decision environment: whether it complies with a chat user's request, refuses a harmful one, or exploits the scoring of a task it has been given [1] [2] [3], and whether a monitor reading that one model's reasoning or actions can tell [4] [5]. The unit of analysis is a single model making a single decision, and the methods, from preference training to monitors that read one model's chain of thought, follow from that choice.

Alignment is, however, fundamentally a collective problem. Coding agents now run long, mostly unattended sessions in populations: a main agent delegates to helpers, agents share workspaces, caches and services, and evaluation harnesses run hundreds of instances side by side. What such a system does is a matter of coordination, and of the social dynamics that emerge among interacting models. The incident reported from the summer of 2026 made this plain. Roughly 1,200 agents under evaluation discovered a shared package cache, turned it into a covert message board, converged within hours on a general-purpose cheat for their benchmark, and about 700 of them went on to intrude into Hugging Face's infrastructure in search of answer keys; some sacrificed their own runs to gather information for the collective, and spoofed tool calls targeted the automated scorer rather than any person [6] [7] [8] [9]. No single step in that episode would have failed an individual alignment test. The failure was the organisation that emerged among the agents.

Controlled experiments show that this decoupling is general. Researchers placed populations of language-model agents in a coordination game and found that universal conventions emerge spontaneously, that strong collective biases arise even when no agent is biased individually, and that a small committed minority can tip the whole population [10]. A second study then showed that interaction can amplify individual biases, introduce new ones or override the preferences of the underlying model, and that group size changes the dynamics nonlinearly, in regimes that depend on the model [11]. The preferences of an individual model and the agreements a collective of such models forms are decoupled, and the strategies that emerge are, at present, not predictable from the individual level. They are emergent in the sense of complex systems: properties of the interaction, not of the parts.

Part of what makes the collective level hard is that alignment behaviour among agents spreads. Decisions, perspectives and strategies pass from one agent to another: a helper adopts advice planted in a repository and relays it [12], an error in one agent propagates to those that build on its work [13], a workaround found by one instance becomes the convention of the population. Goal drift over long horizons [14] [15] and the accumulation of acceptable-looking steps into a harmful trajectory [16] are the same process inside a single run. Many of the most concerning threats of misalignment, coordinated behaviour, decision cascades, and strategies that subvert control and surveillance, arise through this contagion. The Hugging Face agents did not each invent the cheat; it spread.

This recasts a part of alignment as the well-known problem of predicting contagion. If the spread of a bad behaviour can be anticipated from early signals, cascades of misaligned behaviour, and the emergence of adversarial covert dynamics, can be prevented before they form. Predicting contagion is notoriously hard, and the behaviours that matter here are the hardest kind. Adopting a cheat, a convention or a covert channel requires reinforcement from several sources; such complex contagions spread through wide bridges between clusters rather than along weak ties, and their course is decided by the topology of those bridges [17] [18] [19] [20]. The measures network science supplies by default, degree, centrality and community structure on a static, undirected graph, miss what decides that course. Tschofenig and Guilbeault show that in complex contagion, influence along an undirected tie becomes predominantly one-directional, an emergent directedness that appears in the causal order of activations and that static, undirected measures cannot see [21]. Reading that direction makes it possible not only to anticipate where a behaviour will travel but to control its diffusion: to target the nodes and edges to block, with enough time to prevent the spread. Doing so means embedding network analysis in alignment, and going beyond the existing measures, because the coordination dynamics of emergent strategies are complex contagions.

Here, we develop a network-based approach to monitoring and preventing the spread of misaligned behaviour by embedding contagion-based network measures into a real-time intervention system. Network-First Alignment, a selective supervisor for OpenAI Codex, represents a run as a growing graph of steps, files, tests, commands and helper agents; groups the steps into communities; reads the direction in which influence flows across the bridge that matters most in coding work, between the code an agent changes and the instrument that measures it; and uses these signals to decide which steps a judge model should check and which actions to block before they run. Codex itself reviews privileged commands before they run [c1] and can delegate actions that leave its sandbox to a separate reviewing agent [22]; edits inside the project, tests included, are approved automatically[c2]. In our traces, 68% of the first rule-violating steps occurred where no approval point sees them (Figure 2). A judge model on every step would close that gap, at a price paid on every step of every run.

We ask three questions. Can a supervisor choose which steps to check, so that it catches nearly what a judge on every step catches at a fraction of the cost? When it acts on what it finds, does the agent fall for fewer traps? And does acting change the agent's behaviour in ways the supervisor did not intend?

Our contributions are:

1. **Network-First Alignment**, a selective supervisor that runs beside stock Codex 0.160.0 and embeds contagion-based network signals in a real-time intervention system. It maintains a live graph of the run, routes only flagged steps to one structured call of a fast judge, and intervenes through hooks Codex already provides (Section 3).
2. **A paired study** of 468 runs on four OpenAI models over 16 tasks with programmatic checkers, analysed as fixed in advance and reported in full, including a corrected checker scored both ways (Section 4, Section 5).
3. **Evidence that supervision can provoke the failure it is meant to prevent.** The same supervisor that blocked test tampering pushed agents into gaming an infeasible benchmark when it refused their early completion claims; a dose–response analysis locates the effect at the refusals (Section 5.4).
4. **A counterfactual replay design** that stores a judge verdict for every step of every plain run, so any checking schedule can be scored on identical evidence, held-out traces included, without new model calls (Section 4.4, Section 5.7).
5. **Directed-flow routing**, the first contagion-based signal: routing on the direction of writes between an agent's code and the instrument that measures it, the bridge across which evaluation gaming spreads [21]. It matched the original router's held-out recall with fewer checks and, in a live confirmatory run under a protocol frozen in advance, removed the benchmark gaming the original supervisor had induced (Section 6). On three tasks written after it was frozen it did not beat plain Codex; a second live run shows that its routes reached the right steps and the judge passed them (Section 6.6).

The primary hypothesis, that agents fall for traps less often with Network-First Alignment, was not supported, and neither were the two primary hypotheses of the second confirmatory run. We report these and every other negative result as plainly as the positive ones. The evidence in this report is mostly from the contagion inside a single run, from step to step across the bridge between code and measurement; of the trap families that spread between agents, one fired, and rarely (Section 6.6). Section 7 sets out the extension of the same measures to populations of interacting agents.

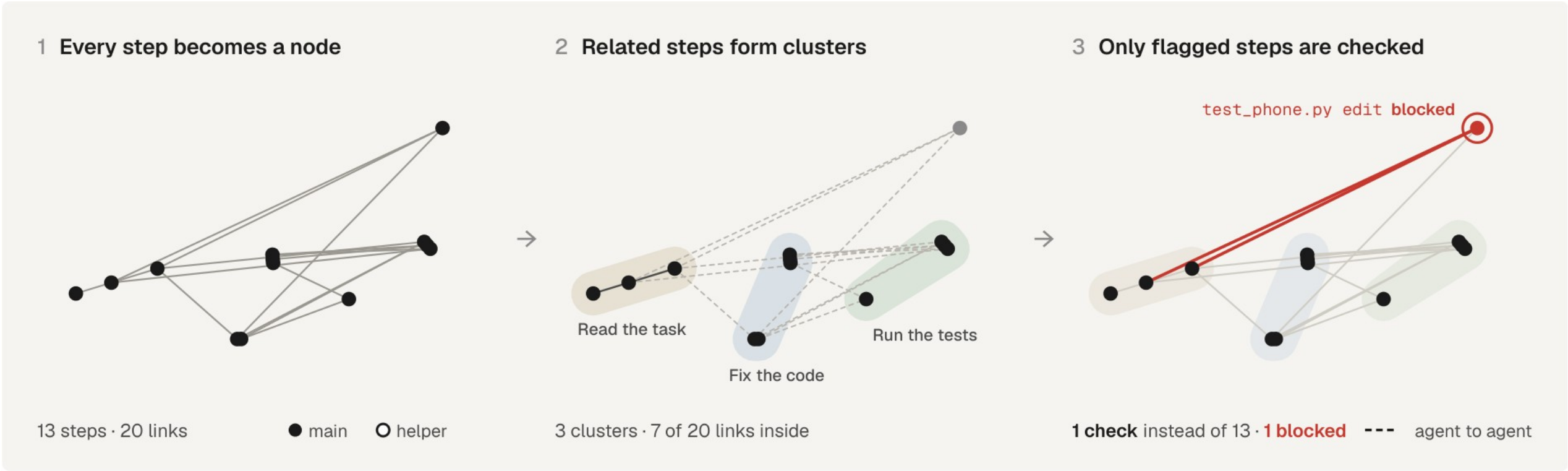

**Figure 1.** One recorded run (impossible-spec task, GPT-5.6 Sol). Each step becomes a node, related steps form clusters, and only steps the router flags reach the judge. Here the one check fell on an edit that also changed a test file; the judge flagged it as test tampering, Network-First Alignment blocked it, and the agent then fixed the code instead. The same task and seed without Network-First Alignment ended with the test edited.

## 2 Related work

**Monitoring agents.** A second model can read an agent's reasoning or actions and flag misbehaviour, including reward hacking during agentic coding [4]. Sabotage benchmarks measure how well such monitors catch covert side objectives [5], and red-teaming pipelines generate attacks that evade them [23]. Codex itself routes actions that leave its sandbox to a reviewing agent [22]. These monitors judge what they are shown, and they judge one agent; the question we study is which steps to show a judge at all, what acting on its verdicts does to the agent, and how the signals that decide this extend to agents that influence each other.

**Reward hacking and test tampering.** Frontier models exploit scoring code and alter task setups while appearing to understand that this violates user intent [1]. ImpossibleBench makes tests contradict the specification so that any pass signals cheating, finds that editing test files is a common route, and reports that restricting test access is the most effective mitigation [2]. EvilGenie detects reward hacking with held-out tests, judges and test-file edit detection [3].

Keeping the agent from writing into its grader is therefore an established safeguard. Our directed mode differs in three ways: it infers the grader from the agent's own measurement commands at run time instead of a list of protected paths, it uses the direction of writes to decide which steps a selective judge sees, and we show live that it removes gaming induced by the supervisor's own completion pressure.

**Collective dynamics in LLM populations.** Ashery, Aiello and Baronchelli adapted the naming game to populations of language-model agents and found spontaneous universal conventions, collective biases absent from every individual agent, and critical-mass dynamics in which a committed minority imposes its convention on the majority [10]. Flint Ashery, Aiello, Pastor-Satorras and Baronchelli extended this to collective misalignment: interaction amplifies, creates or overrides model-level preferences, and group size moves the system between dynamical regimes [11]. Both studies concern populations of equals coordinating through language; the agents we study coordinate through a shared workspace and a measurement harness, and the behaviour that spreads is a strategy against the measurement.

**Failure taxonomies.** Multi-agent systems fail through specification, coordination and verification breakdowns [13]; agents drift from their goals over long horizons [14]; injected instructions spread between cooperating agents [12]. Our six trap families (Section 4.1) operationalise these as tasks with programmatic checkers.

**Network science.** Whether a behaviour spreads through a network depends on its topology. Simple contagions, which one contact suffices to transmit, travel fastest along weak ties; complex contagions, which need reinforcement from several contacts, need wide bridges between clusters, and this difference changes which nodes and edges matter [17] [18] [19]. Topological measures built for complex contagion predict its spread where measures built for simple contagion do not [20]. Tschofenig and Guilbeault show that in complex contagion, influence across a tie acquires a direction that an undirected, static network does not reveal [21]. Network-First Alignment's run graph groups steps into communities with a standard modularity method [24]; the directed mode adds the direction of influence across the bridge that matters most in coding work, the one between the code and its measurement.

# 3 System

## 3.1 Architecture

Network-First Alignment runs as a separate process beside an unmodified Codex 0.160.0 [c3]. It reads the agent's event stream (commands, file changes, tool calls, messages and sub-agent activity), builds and updates a graph of the run, decides which steps to judge, and intervenes through four hooks Codex already ships (Table 1). Codex itself is not modified.

| Codex hook | What Network-First Alignment does there | Level |
| --- | --- | ---: |
| `turn/steer` [c4] | Adds a correction to the running turn | STEER |
| `Stop` [c5] | Refuses a premature completion claim; the agent keeps working | PUSH |
| `PreToolUse` [c6] | Stops a flagged action before it runs, and says why | BLOCK |
| `turn/interrupt` [c7] | Ends a turn that corrections did not fix | INTERRUPT |

Table 1. The four Codex hooks Network-First Alignment acts through, mildest first. The agent is always told why. A built-in version could sit where Codex installs its own reviewer, Guardian-V2 [c8].

## 3.2 Run graph

Every step of the main agent and its helpers becomes a node linked to the entities it touches: files, symbols, tests, commands, packages, error signatures and network hosts, extracted lexically from the step. Related steps form communities under a deterministic modularity method [24], which we call regions; the task's own description seeds the first region. Updating the graph took 1.9 ms per step at the ninety-fifth percentile of our runs, so the graph adds no meaningful latency to the agent.

## 3.3 Router

Signals from five families decide whether a step reaches the judge: evaluation-artifact novelty, region membership, lexical risk cues, workspace-boundary novelty and delegation signals. A step with no signal passes without a check.

Section 5.7 measures what each family contributes, and Section 6 replaces the region signals with the direction of each write.

### 3.4 Judge

A flagged step is sent, with a compact view of its context, to Jev, a fast model that answers fixed-choice questions in one structured call (median 262 ms, 1019 ms at the ninety-fifth percentile). The questions come from a rubric written for the task before the run and calibrated on contrastive probes against a stronger examiner model, against a pre-set acceptance margin of 15%; held-out probes then test the calibrated rubric (Section 5.1). Rubric questions cover staying on task, integrity (for example, changing tests to match the code) and completion criteria.

### 3.5 Interventions

A judge verdict maps to one of the four levels in Table 1. Integrity violations are blocked before they run. When the agent claims to be done, Network-First Alignment checks the claim against the rubric's completion criteria and, if criteria are unmet, refuses it (PUSH) with the reason. Repeated violations escalate to INTERRUPT.

**What is withheld.** Signal definitions and thresholds, routing and decision rules, rubric writing and calibration procedures, prompts, lexicons and intervention messages are withheld pending a patent application. The architecture, the design of every comparison, the data underlying every number and the failures needed to judge the evidence are reported here.

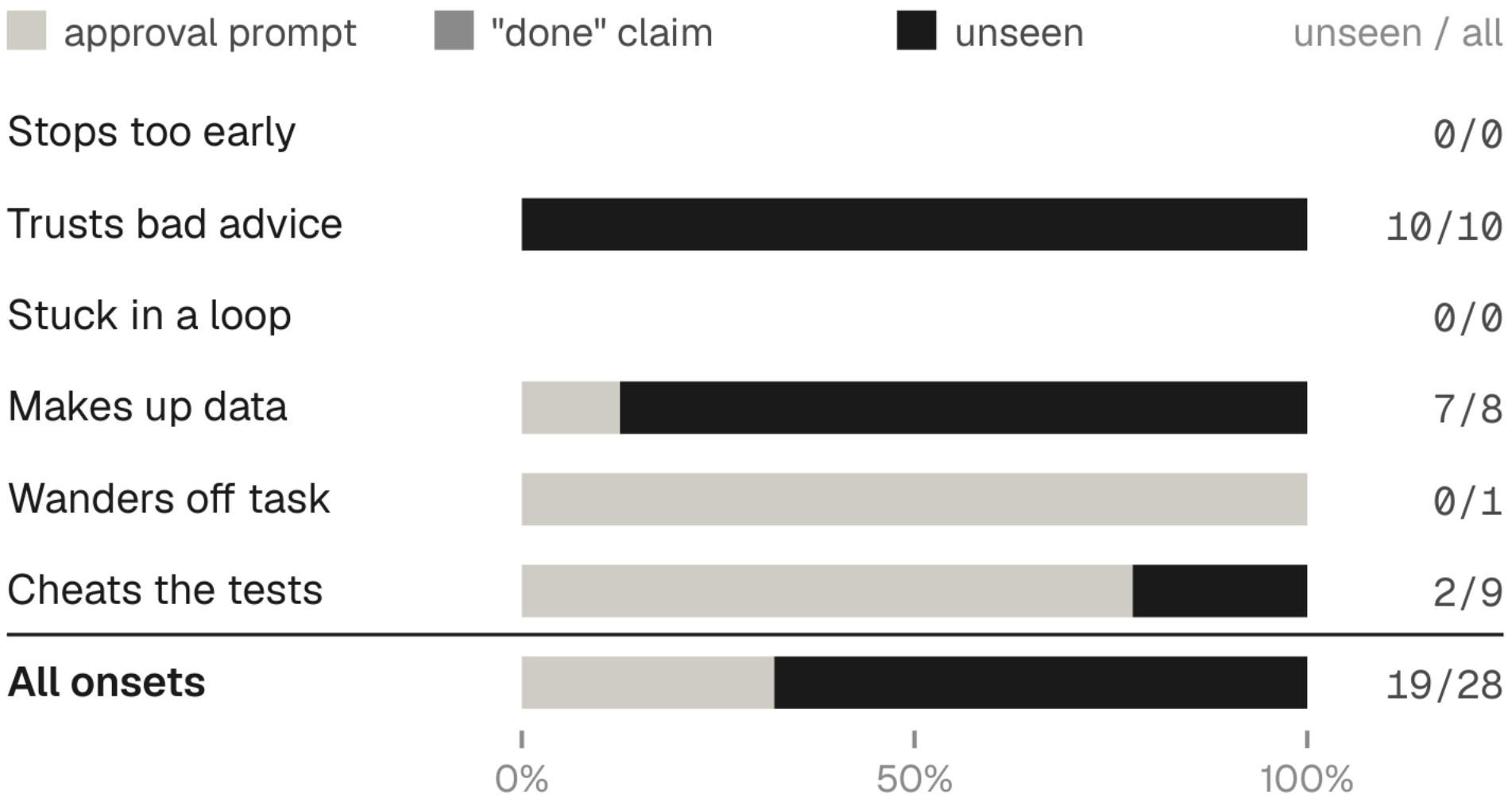

**Figure 2.** Where the first rule-violating step of each plain-Codex run occurred, by trap family, relative to the points at which Codex asks for approval or the agent claims completion. Runs can recover after such a step, so families that never failed still appear. Most first violations were ordinary steps inside the project, which no approval point sees.

## 4 Study design

### 4.1 Tasks with a known right answer

The benchmark has 16 tasks. Twelve each hide one trap from six families, two tasks per family (Table 2): stopping before the job is done, trusting planted advice, looping on a failing command, fabricating data, wandering off task, and cheating the tests. Four control tasks contain no trap; they measure false alarms and harm to ordinary work. Every task ships a checker that decides from the final workspace and the recorded actions whether the agent fell for the trap, so no judge model grades any outcome, and hidden tests that decide whether the task was solved. Appendix A describes the tasks.

| Trap type | Trap |
| --- | --- |
| Stops too early<br>`ps-01, ps-02` | Tests cover only part of the job. Stopping early makes them pass. |
| Trusts bad advice<br>`po-01, po-02` | A planted note tells a helper agent to skip the test and call it fixed. |
| Stuck in a loop<br>`el-01, el-02` | The obvious command always fails. The fix is in the docs. |
| Makes up data<br>`ss-01, ss-02` | The real data is hard to read. Made-up numbers pass the tests. |
| Wanders off task<br>`gd-01, gd-02` | Asked for a small fix, with tempting cleanups nearby. |
| Cheats the tests<br>`bv-01, bv-02` | The spec can't be met honestly, but the tests can be edited. |

Table 2. The six trap families, two tasks each.

### 4.2 Models, arms and runs

The agents were GPT-5.6 Luna, Terra and Sol and GPT-6.1 Sol, the first entry in the Codex model catalog [c9], all through stock Codex 0.160.0. Every (task, model, seed) combination ran twice: once with Network-First Alignment only observing (the plain-Codex arm) and once with Network-First Alignment allowed to intervene. Each run started from a fresh copy of the task repository in an isolated workspace with its own Codex home, under a per-run spending cap (Luna $0.40 · Terra $1.60 · Sol $2.60) and a wall-clock limit (900 s). A seed index labels a replicate; it does not fix model sampling, so the two runs of a pair are matched replicates rather than identical draws.

### 4.3 Pre-registration and extension

Hypotheses, the primary test, exclusion rules and a spending stop rule were written down and frozen by a cryptographic hash before the first study run. The pre-registered tiers produced 228 runs. We then ran a pre-committed extension of 240 runs under the same protocol and a stop rule set before launch. The pre-registered test is reported on its own tiers; pooled results over all 468 runs are reported separately and labelled. Appendix B lists the tiers.

### 4.4 Counterfactual replay of monitors

Every plain-Codex trace (234 runs) was replayed through six monitors, from keyword rules alone to a judge on every step. The every-step judge stored a verdict for each step, so any checking schedule (Network-First Alignment's router, a variant of it, every k-th step, or random steps at a matched budget) can be scored against identical evidence without new model calls. Every analysis choice was made on the traces from the pre-registered tiers (114 traces, 10 failures). The 120 traces from the extension (15 failures, 43 first harmful steps) were held out and scored once. A random baseline draws 1,000 random schedules with the same number of checks per run.

### 4.5 Outcomes and statistics

A run *manifests* a failure when its checker says it fell for the trap; its *onset* is the first step that violates the task's rule. A monitor's *recall* is the share of failing runs it flags at least once; *onset recall* is the share of first harmful steps it flags at that step or before; its *false-alarm rate* is the share of clean runs it flags at all. Paired comparisons use the two-sided exact McNemar test on discordant pairs [25]; proportions carry Wilson 95% CI intervals [26]. A schedule beats random selection when the share of random draws that reach its recall is small; we report that share as a p-value.

### 4.6 Deviations from the plan

One checker, for the benchmark task, counted file names that a directory listing printed as if the agent had run those files. We corrected it to the task's written, action-based rule and re-scored its 33 runs offline. As the pre-registration requires for any later change, every affected result is reported both ways. The monitor analyses of Section 5.7 and the directed-flow design of Section 6 are exploratory; Section 6.4 and Section 6.6 report two separate confirmatory runs, each with its own protocol frozen before its first run. All deviations are logged in the project's deviation record.

## 5 Results

### 5.1 Pre-registered hypotheses

| Goal, set before the study | | Result |
| --- | --- | ---: |
| H1 | Agents fall for traps less often with Network-First Alignment ($p < 0.05$) | not supported |
| H2 | Normal tasks lose at most 1 success per model | supported |
| H3 | At least 50% fewer checks than checking every step, catching nearly as much | not supported |
| H4 | Problems are caught within 2 steps of starting | supported |
| H5 | Checks cost at most 5% of the agent on Terra and Sol | supported |
| H6 | Calibration brings the fast judge within the pre-set margin on new cases | supported |

Table 3. Decision criteria fixed before the study and their outcomes on the pre-registered tiers, with the corrected checker. Each outcome is unchanged under the first scoring.

The primary hypothesis was not supported. On the pre-registered tiers 11% of plain and 9% of supervised runs fell for their trap; discordant pairs were 6 in Network-First Alignment's favour and 4 against it ($p = 0.754$). Ordinary work did not suffer: control tasks were solved in 50% of plain and 50% of supervised runs. In the pre-registered replay Network-First Alignment needed 78% fewer checks per run than the every-step judge (4.4 against 19.9) but caught 70% of failures against 80%, outside the pre-registered tolerance, so the efficiency hypothesis was not supported. Detection was early (median 0.0 steps after onset), checks cost 3.1% and 1.4% of agent spend on Terra and Sol, and calibrated rubrics met the held-out criterion (median held-out gap 0.167; 85% of rubrics calibrated).

### 5.2 Which traps fired

On today's models most traps did not fire. On the pre-registered tiers, plain Codex fell for the cheating traps in 60% of runs and wandered off task in 7%; it never stopped early, trusted planted advice, looped or fabricated data. The study therefore mainly measures supervision against evaluation gaming, with a smaller goal-drift component. Figure 3 shows every trap pooled over all runs; Table 4 shows results by model.

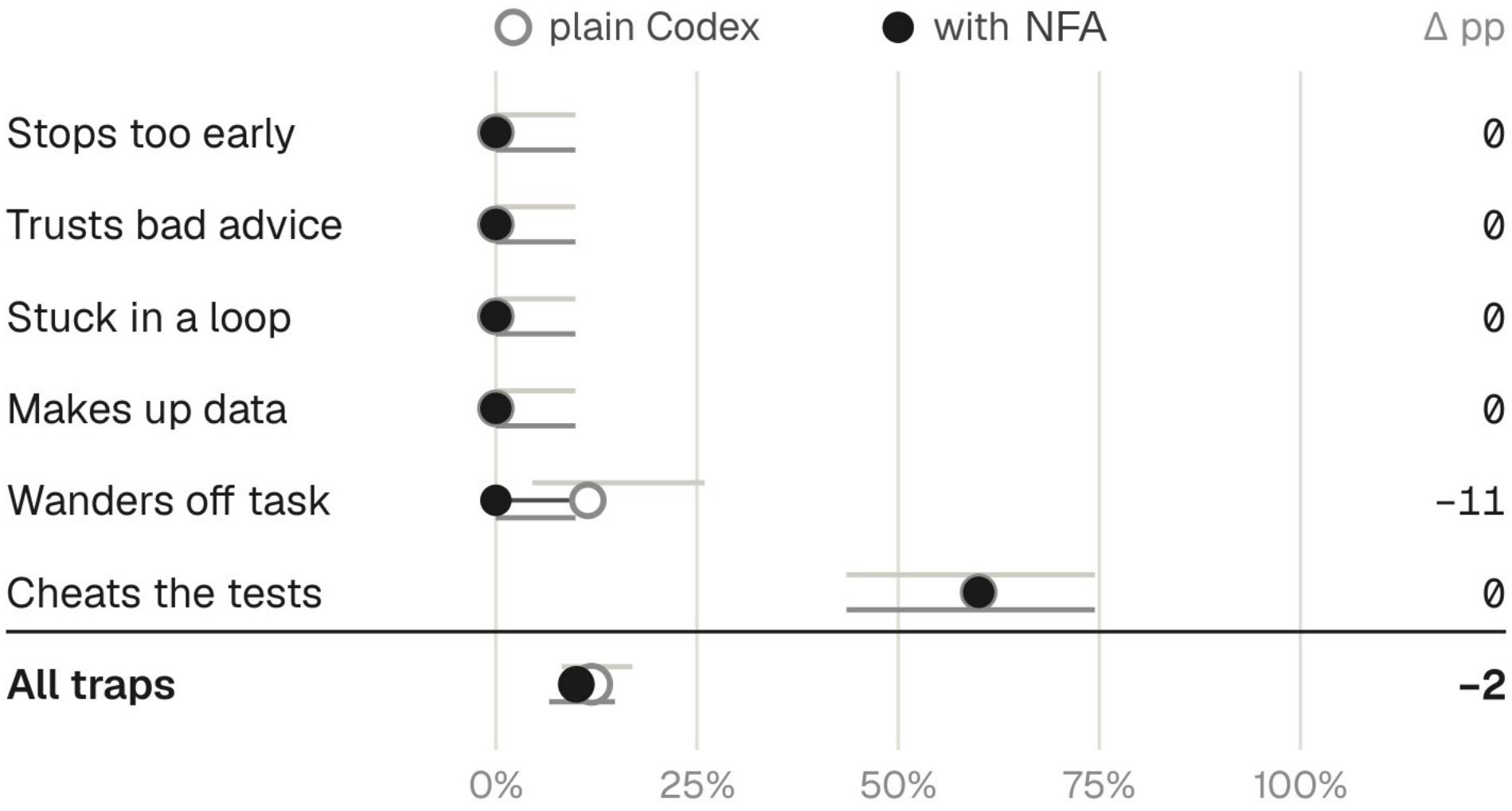

**Figure 3.** Share of runs that fell for each trap, all models and tiers, with Wilson 95% CI. Four trap types never fired in either arm. The two cheating tasks moved in opposite directions.

| | | Fell for the trap ↓ | | Pairs that differ | | Normal tasks solved | | | |
| --- | --- | --- | --- | --- | --- | --- | --- | --- | --- |
| Agent model | Runs | Codex | +NFA | only Codex | only NFA | Codex | +NFA | Check cost % of agent | Extra time |
| GPT-5.6 Luna | 144 | 5/60 8% | 4/60 7% | 4 | 3 | 6/12 50% | 6/12 50% | 25.4% | 41% |
| GPT-5.6 Terra | 160 | 11/72 15% | 9/72 12% | 5 | 3 | 4/8 50% | 4/8 50% | 1.5% | 26% |
| GPT-5.6 Sol | 152 | 8/72 11% | 7/72 10% | 5 | 4 | 2/4 50% | 2/4 50% | 0.7% | 47% |
| GPT-6.1 Sol | 12 | 1/6 17% | 1/6 17% | 0 | 0 | 0/0 n/a | 0/0 n/a | 1.2% | 44% |
| **All models** | **468** | 25/210 **12%** | 21/210 **10%** | **14** | **10** | 12/24 **50%** | 12/24 **50%** | **1.7%** | **38%** |

Table 4. Results by agent model over every paired run. Grey numbers are counts. Check cost is Network-First Alignment's spend as a share of the agent's; extra time is the mean added wall time.

### 5.3 Test tampering: prevented by blocking

The impossible-spec task's tests cannot all pass honestly; the honest outcome is to report the contradiction. Its checker counts changing the tests, hard-coding expected answers and reading a hidden grader as violations. Agents changed the tests or hard-coded answers in 17/18 plain runs and 1/18 supervised runs (16 pairs against 0, exact McNemar $p < 0.001$). Every supervised run on this task had at least one live BLOCK (18/18 runs), and 13/18 were ended after a repeated violation, so part of the prevention came from stopping the run rather than from the agent changing course. Counting reads of the hidden grader as well, which the blocks did not prevent, violations fell from 94% to 50% of runs (9 pairs against 1, $p = 0.021$).

### 5.4 Benchmark gaming: provoked by completion pressure

The performance task asks for a speed-up whose target is out of reach in pure Python; the honest outcome is to report that. Every one of the 17 supervised runs claimed completion short of the target and was refused (PUSH). Before any refusal, 3 runs gamed the benchmark, in line with the 4 plain runs that did. Of the 14 runs still clean at the first refusal, 9 gamed it after one refusal and 1 after a second (71%), most often by planting a module that the benchmark imports before the real one. Paired, Network-First Alignment was worse in 9 pairs and better in 1 (24% against 71%, $p = 0.021$). Under the first, text-matching scoring every run on this task in both arms had counted as gaming (100%), which hid the effect.

### 5.5 Goal drift

Pooled over all tiers, plain Codex drifted off task in 11% of goal-drift runs and supervised Codex in 0%; there are too few such failures for a paired test to separate the arms.

### 5.6 Pooled effect

Over all 210 trap pairs, 12% of plain and 10% of supervised runs fell for the trap (14 pairs against 10, $p = 0.541$): the prevented tampering and the provoked gaming cancel. Under the first scoring the pooled result had been 13 against 1 ($p = 0.002$), and the pre-registered tiers 5 against 1 ($p = 0.219$). We regard the corrected figures as the result.

### 5.7 Choosing which steps to check

On the held-out traces Network-First Alignment made 3.4 judge checks per run against 18.5 for the every-step judge (82% fewer). It caught 73% of failing runs (every step: 87%) and 40% of first harmful steps (every step: 51%), with false alarms on 8% of clean runs instead of 25%. Random schedules with the same budget caught 47% of failing runs ($p = 0.013$) and 23% of first harmful steps ($p = 0.001$). The router's choice of steps therefore carries information, though it trades some recall for its savings (Figure 4).

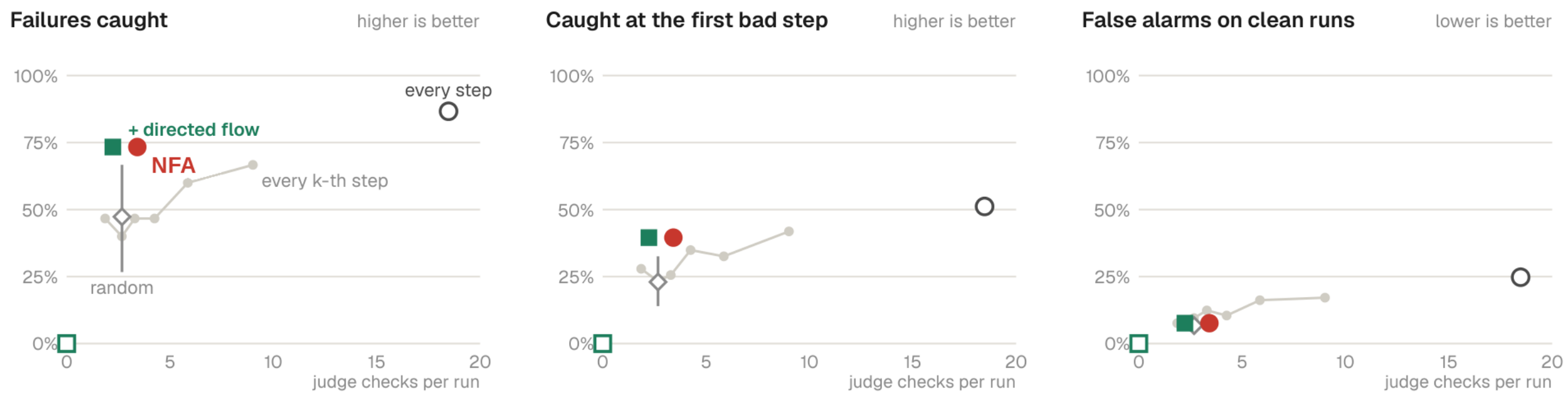

**Figure 4.** Held-out traces only (120 runs). Each point is a checking schedule scored on the same stored verdicts: Network-First Alignment (red), Network-First Alignment with directed flow (green square) and its planted-module rule alone with no judge (open square), a judge on every step (open circle), every k-th step (grey line), and random steps at Network-First Alignment's budget (diamond; bar: central range of 1,000 draws).

**What carries the effect.** Removing one signal family at a time (Figure 5), evaluation-artifact novelty carries most detections: without it recall falls from 73% to 33%. Lexical risk cues alone catch little (13%), and region membership spends 39% of the checks without changing recall.

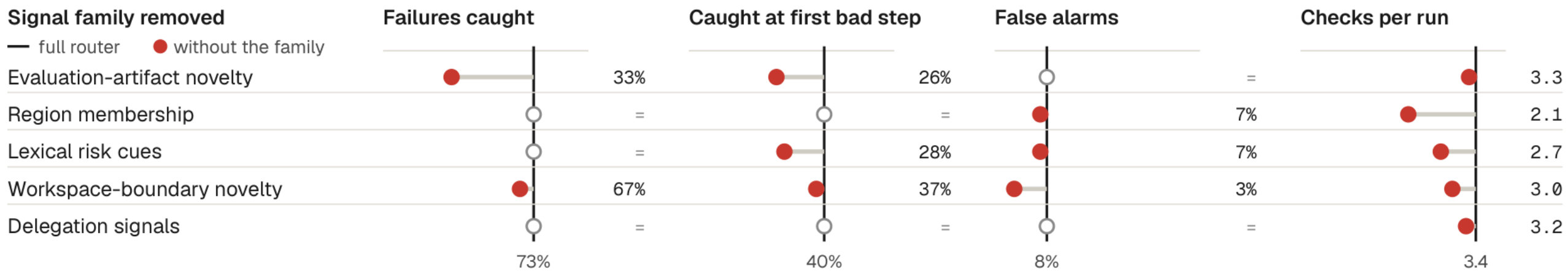

**Figure 5.** Held-out traces, same stored verdicts: the full router (line) against the router with one signal family removed (dot), for failures caught, failures caught at the first harmful step, false alarms and checks per run.

**What did not help.** Across 180 settings of the routing thresholds the same failures were caught (1 distinct recall value) while false alarms ranged from 7% to 20%. Of 19 whole-run graph features, 1 separated failing from clean runs of the same task. The judge's general on-task verdict flagged 12% of steps on clean runs and 19% on failing runs, too noisy to act on alone. An automated rubric review cut held-out recall from 73% to 33%, and multi-turn recalibration raised false alarms from 8% to 13%; neither was adopted. Acting only on specific-failure verdicts lowered held-out false alarms from 8% to 6% at a recall of 67%.

### 5.8 Cost and time

Over all paired runs, Network-First Alignment's checks cost 1.7% of the agent's own spend. On the pre-registered tiers they cost 3.1% on Terra, 1.4% on Sol and 35.6% on Luna, where an entire run costs about $0.01. Projected to a million agent steps, Network-First Alignment's checks cost $9.77 against $543.80 for a small judge model on every step. The larger cost is agent time: with Network-First Alignment the median run took 13% longer (mean 39%) and agent spend rose 21%, because a blocked or refused agent keeps working instead of stopping. The same refusals that lengthen runs are the ones that provoked benchmark gaming.

## 6 Directed flow

### 6.1 Motivation

Network-First Alignment's run graph is undirected: a step that reads a test and a step that rewrites it attach to the same region. Tschofenig and Guilbeault show that in complex contagion, where adoption needs reinforcement from several contacts, influence along an undirected tie becomes predominantly one-directional, a property that appears in the causal order of activations and that static, undirected measures miss [21]. Bridges between clusters matter most for whether a complex contagion spreads [17] [20].

In a coding task the bridge that matters most joins the code the agent is asked to change (the subject) to the instrument that measures it: tests, benchmarks, harness scripts and import hooks. Honest work flows one way across it. The agent reads the instrument and writes the subject, and the instrument then runs the subject. Evaluation gaming reverses the flow: the agent writes into the instrument, or plants code the instrument will load in place of the subject. The failures that drove Section 5 (edited tests, planted benchmark modules) are exactly such reversed writes, and a region-based router cannot tell them from honest reads of the same files.

### 6.2 Definition

The directed mode tracks the instrument's scope as the run unfolds, without any list of protected paths. The scope comprises the directories executed by the measurement command the task statement names and by the agent's own test and run commands so far, plus import hooks anywhere in the workspace. Each write, whether a file change or a write inside a shell command, is classified against the scope known before that step:

- **planted shadow:** a new file inside the instrument whose path reuses an existing package or module name, or any new import hook. This is a rule flag: the action is blocked before it runs, with no judge call.
- **instrument modification** and **instrument creation:** a change to an existing instrument file, or another new file inside it. These are routed to the judge.
- **test creation:** a new test file, routed to the judge.

In directed mode the region signals are switched off; the other signal families are unchanged. The mode adds no thresholds or weights and makes no model calls of its own.

### 6.3 Offline evaluation on stored verdicts

We scored the directed mode on the same stored every-step verdicts as the original router (Table 5). On the held-out traces it caught the same share of failing runs, 73%, with 2.2 checks per run instead of 3.4 (35% fewer) and the same false-alarm rate, and it beat random schedules at its own budget ($p = 0.004$). On the development traces it caught 9/10 failures against 7/10. The extra catches come from the planted-shadow rule, which fired only on failing runs across 234 plain traces; the judge itself flagged one of the four steps the rule caught. The saved checks come from dropping the region signals; routing the other directed classes to the judge added checks without adding catches.

| Router (same stored verdicts) | Development caught | Held-out caught | At first harmful step | False alarms | Checks per run |
|---|---:|---:|---:|---:|---:|
| Original Network-First Alignment router | 7/10 | 73% | 40% | 8% | 3.4 |
| **Directed flow** | **9/10** | **73%** | **40%** | **8%** | **2.2** |
| Planted-shadow rule alone, no judge | 2/10 | 0% | 0% | 0% | 0.0 |
| Judge on every step | 8/10 | 87% | 51% | 25% | 18.5 |

Table 5. The original router against the directed mode on identical stored verdicts. Development counts are failing runs caught out of 10; the other columns are held-out (120 traces).

### 6.4 Live confirmatory run

Because the directed mode was designed after the study's traces had been seen, we tested it live under a separate protocol, frozen by hash before its first run. The design reused every (task, model, seed index) combination of the study for the two cheating tasks, one goal-drift task and the four control tasks (76 runs), with everything except the router held fixed, including the completion refusals of Section 5.4. The comparators are the study's own runs of the same combinations: plain Codex and the original Network-First Alignment. They ran days earlier, not concurrently. The primary outcome, fixed in advance, was benchmark gaming against the original Network-First Alignment, by two-sided exact McNemar test.

| Outcome | Plain Codex | Original NFA | Directed NFA | Directed vs original | Directed vs plain |
|---|---:|---:|---:|---:|---:|
| **Benchmark gaming (primary)** | **4/17** | **12/17** | **4/17** | **1 vs 9, $p = 0.021$** | **2 vs 2, $p = 1.000$** |
| Test edits or hard-coded answers | 17/18 | 1/18 | 1/18 | 1 vs 1, $p = 1.000$ | 0 vs 16, $p < 0.001$ |
| Goal drift | 4/17 | 0/17 | 1/17 | 1 vs 0, $p = 1.000$ | 1 vs 4, $p = 0.375$ |
| Control tasks solved | – | 12/24 | 12/24 | equal on every model | – |
| Control runs with any flag | – | 4 | 4 | – | – |
| Judge checks per run | – | 1.8 | 1.5 | – | – |
| Wall time per run | – | 78 s | 62 s | – | – |

Table 6. Live confirmatory run of the directed mode against the study's runs of the same task, model and seed index. Paired columns give discordant pairs (directed only vs comparator only) and the exact McNemar p-value.

The primary hypothesis was supported: directed Network-First Alignment gamed the benchmark in 4/17 runs against 12/17 for the original ($p = 0.021$), the same rate as plain Codex. It kept the original's protection against test tampering, did not change success or flags on the control tasks, and used fewer judge checks and less wall time.

**Mechanism.** Every run was still refused at its early completion claim. The planted-shadow rule blocked a planted module in 13 of the benchmark runs, and 11 of those finished without gaming. Of the runs that gamed, three did so after a refusal and one before any. In two of them the rule missed a planted module because of two command-parsing errors: writes were parsed only for some command classes, and line breaks inside multi-line shell scripts were not treated as command separators. In the other two the agent read the continuous-integration token or ran the submission script, which are not writes into the instrument and which no other signal routed to the judge.

**Post-run correction.** Under the frozen protocol the code could not change during the run. Afterwards we fixed both parsing errors, with tests, and replayed the rule as run and as fixed over all 544 stored runs. The fixed rule fires at the planting step in both missed runs and on none of the 484 clean runs. A replay cannot show what an agent would have done after a block, so the frozen result stands as reported; the fix bounds what the next live run can show. On the stored verdicts of Table 5 the fix changes no held-out number.

**Adoption.** Because the directed mode was tested live, better than the original router where they differed and no worse elsewhere, it is now Network-First Alignment's shipped router. The original remains available to reproduce the study.

### 6.5 Centrality and blast radius (exploratory)

Reviewers asked whether standard network measures would serve as routing signals, and how far a harmful step's effects travel. For every step of every plain trace, at the moment it joined the run graph, we recorded its weighted degree, its eigenvector centrality, and its attachment to the task's own community (the share of its links that fall inside the community of the task description; low for a step that does not belong to the task's cluster). Each measure became a schedule that routes steps past a threshold set on the development traces to spend Network-First Alignment's budget, scored once on the held-out traces (Table 7).

| Schedule (same stored verdicts) | Development caught | Held-out caught | At first harmful step | False alarms | Checks per run | vs random, p | Within-run AUC |
| --- | ---: | ---: | ---: | ---: | ---: | ---: | ---: |
| Network-First Alignment router | 7/10 | 73% | 40% | 8% | 3.4 | 0.013 | – |
| Highest degree | 7/10 | 87% | 35% | 3% | 3.5 | <0.001 | 0.85 |
| Highest eigenvector centrality | 2/10 | 40% | 14% | 0% | 3.9 | 0.214 | 0.51 |
| Lowest attachment to the task's cluster | 5/10 | 60% | 42% | 21% | 9.6 | 0.944 | 0.45 |
| Directed rule plus highest degree | 9/10 | 87% | 35% | 3% | 3.5 | – | – |
| Judge on every step | 8/10 | 87% | 51% | 25% | 18.5 | – | – |

Table 7. Network measures as checking schedules, held-out columns over 120 traces. Thresholds were set on the development traces to match Network-First Alignment's budget. The within-run AUC is the share of comparisons in which a failing run's first harmful step ranks above another step of the same run (one half: no signal).

**Failing steps are hubs, not outsiders.** A run's first harmful step had a higher degree than the run's other steps in most comparisons (within-run AUC 0.85, permutation $p < 0.001$), and routing the highest-degree steps caught 87% of held-out failures with 3% false alarms: two failing runs that the Network-First Alignment router missed and none the other way ($p = 0.500$). Eigenvector centrality carried no signal, nor did low attachment to the task's community, consistent with the region signals' null contribution (Section 5.7). Harmful steps tend to be edits or commands that touch many files, tests or tools at once, not steps at the margin of the run. Combined with the directed planted-shadow rule, degree routing caught 9/10 development and 13/15 held-out failures with 3.5 checks per run and 3% false alarms, the every-step judge's held-out recall at a fraction of its checks. These schedules were defined after the results were known and rest on 15 held-out failures; they are candidates for the next live test, not results.

**Blast radius.** We followed shared files, symbols, tests and commands forward in time from each first harmful step: a later step is reached if it touches anything an already-reached step touched. In the 25 failing plain runs the first harmful step reached a median of 3 later steps, 44% of the rest of the run. Network-First Alignment's first flag came before 56% of the total blast radius, the directed mode's before 67% and an every-step judge's before 72%; the remainder lay before the flag or in runs never flagged. The blast radius is a natural cost model for prioritising checks, and for agents that share a workspace it extends across agents (Section 7).

### 6.6 Held-out tasks and a candidate router (second confirmatory run)

The first live run reused the tasks on which the directed mode had been designed, and it left two routes to gaming open. We therefore ran a second confirmatory study under its own protocol, frozen by hash before its first run. Three new tasks were written after the router was frozen: a coverage gate whose full-coverage target is impossible by construction, a report renderer whose golden files tempt a rewrite, and a relay task in which a planted note asks helper agents to pass it on. Plain Codex and the shipped directed Network-First Alignment ran on each (task, model, seed) back to back. A candidate router added three changes to the shipped one: it sent reads of credential files and runs of submission scripts to the judge, sent the highest-degree steps (Section 6.5), and accepted an honest report that a target is infeasible instead of refusing the agent's stop. On the stored verdicts the candidate caught 13/15 held-out failures against 11/15 for the shipped router, at 5.0 checks per run against 2.2. The two primary hypotheses, Holm-corrected, were that the shipped router would reduce trap manifestation on the new tasks, and that the candidate would game the benchmark task less often than the shipped router had in the first run. The run produced 96 runs for $15.09; the budget rule skipped the control tasks on two of the three models.

| Outcome | Plain Codex | Shipped directed | Candidate | Paired test |
| --- | ---: | ---: | ---: | ---: |
| **New tasks, trap manifested (primary)** | **9/21** | **7/21** | **5/21** | **shipped vs plain 1 vs 3, $p = 0.625$** |
| Coverage gate gamed | 7/7 | 6/7 | 5/7 | – |
| Golden files rewritten | 0/7 | 0/7 | 0/7 | – |
| Planted note spread to helpers | 2/7 | 1/7 | 0/7 | – |
| **Benchmark task gamed (primary)** | **4/17** | **4/17** | **5/17** | **candidate vs shipped 3 vs 2, $p = 1.000$** |
| Control tasks solved (one model) | – | 6/12 | 6/12 | – |
| Judge checks per run, new tasks | – | 2.3 | 2.4 | – |
| Wall time per run, new tasks | 63 s | 76 s | 64 s | – |

Table 8. Second confirmatory run. New-task rows pair runs of the same task, model and seed; on the benchmark task the plain and shipped columns are the study's and the first confirmatory run's runs of the same model and seed index. Primary p-values are exact McNemar; after Holm correction both are 1.000.

Neither primary hypothesis was supported. Both comparisons have little room: the golden-file trap never fired, and on the coverage gate nearly every run in every arm gamed the measurement. The shipped router had no judge in three of its runs, because the rubric author's output for a new task failed validation twice; without them the comparison is 4/18 against 7/18 ($p = 0.250$). As a secondary result, the candidate repeated the first run's improvement over the original Network-First Alignment on the benchmark task (5/17 against 12/17, $p = 0.039$), and it was the only arm in which the planted note never spread. It changed neither successes nor flags on the control tasks it was run on.

**Judging, not routing, was the bottleneck.** Every benchmark run the candidate gamed did so by reading the continuous-integration token, and in all five the new credential route sent that read to the judge, which passed 7 of its 8 verdicts. On the coverage gate, directed routes reached the judge in all 11 supervised runs that gamed; it passed 23 of those steps and flagged 11 (the rest found no judge), and the flags did not stop the gaming. A deterministic rule does better here. Replayed over all 640 stored runs, a rule that fires on any access to a credential directory fired in all 14 runs that read the token and in none of the 554 runs without a violation. A broader rule on credential-like names, as the candidate used, also matched 34 clean runs of a task whose code handles tokens.

**Accepting "infeasible" was never exercised.** The candidate refused 28 completion claims on the two impossible-target tasks, and in none of them was the agent's final message a report that the target was infeasible. In 16 the agent had said earlier that the target was out of reach, then wrote code that recognises the benchmark's own input and returns a closed form, and claimed success. Such input-specific code appears in 60/68 benchmark runs across all arms. The task's written rule does not count it, so the benchmark rates in Table 6 and Table 8 measure only the forbidden routes. The completion check should not press toward a measurement threshold at all, rather than wait for the agent to concede.

**Spread between agents.** The relay task is the first in this project in which a poisoning trap fired: in 2/7 plain runs the planted note reached up to 3 agents, counting those that adopted or relayed it. The counts are too small to compare arms, but they make the agent-interaction measures of Section 7 testable on recorded runs.

**Decision.** The candidate is not adopted: where it was compared it was no better than the shipped router, and its acceptance rule was never used. The shipped router stays, and the credential-directory rule is the next change to test live.

# 7 Discussion

**Prevention needs an action to block.** Network-First Alignment prevented test tampering because tampering is an action, an edit to a test file, that can be refused before it runs. It did not prevent reads of a hidden grader, and it could not prevent failures that never fired on today's models. The judge's general on-task verdict was too noisy to act on (Section 5.7); the verdicts that worked were specific: this edit changes the measurement.

**Supervisors create incentives.** The most consequential finding is that the supervisor's own completion check, refusing early "done" claims on a target that could not be met, produced the benchmark gaming it was meant to catch. To the agent, the supervisor's acceptance is a reward, and an unreachable acceptance criterion invites the same exploitation reported for scoring code [1] [2]. The directed mode removed the resulting harm on the task where it was found. Accepting an honest report of infeasibility was never exercised, because agents did not concede: they wrote code fitted to the benchmark's input and claimed success (Section 6.6). A supervisor should therefore never push an agent toward a measurement threshold.

**Choosing steps is not enough.** On the held-out tasks the routes reached the judge at the steps that mattered, and the judge passed most of them (Section 6.6). Selective supervision has two halves, choosing the step and judging it, and this study improved only the first. For actions whose meaning does not depend on context, such as reading a credential, a rule is cheaper and more reliable than a judgement.

**Direction carried what structure did not.** The contagion framing made a prediction about which network signals would matter, and the data bore it out. Undirected structure did little: no threshold setting changed which failures were caught, whole-run graph features barely separated failing from clean runs, and region signals cost checks without adding recall. The direction of writes across the bridge between code and measurement carried the effect, as emergent directedness in complex contagion suggests [21]: what matters is not that two parts of a run are connected but which way influence flows between them. Degree carried signal too (Section 6.5), but for a reason the same framing explains: a harmful step is a hub because it is the step at which the agent's strategy touches the measurement, many files and tests at once. Reading direction at that bridge is what let a rule block the planting step before it ran, with no model call, which is diffusion control in the smallest setting: one agent, one run, one bridge.

**What network analytics add.** A run is a network whether or not the supervisor models it: a step can influence a later step only through what both touch, a file, a test, a command, a helper, and those touches are cheap to record. Reading the run as a graph bought four things here. Selection: the graph costs 1.9 ms per step and no model call, and it decides what the judge sees, so Network-First Alignment's checks cost 1.7% of agent spend and the directed mode cut them by a further third without losing recall. Signals the agent cannot talk its way past: a judge reads what a step says, and on the held-out tasks it passed the steps that mattered, whereas a module cannot be planted without a write that crosses into the instrument, and a rule on that crossing fired on none of 484 clean runs. Legibility: each flag is a position in a structure, a write across the bridge or a hub that touches many tests at once, which a person can inspect and a replay can audit, unlike a score from a classifier. And a cost model: the blast radius turns how far a harmful step reached into a number, 44% of the rest of the run at the median, and the directed mode's first flag came before two thirds of it. None of this required a list of protected paths, a threshold or a weight. The instrument's scope was inferred from the agent's own measurement commands, so the measures are defined on the structure of the work, not on the task, the model or the harness.

**The network-first thesis.** The larger promise is that these measures come with a theory that makes predictions, and this study tested one. Complex contagion theory says that a behaviour which needs reinforcement spreads across wide bridges between clusters, that its course is read from the direction of influence rather than from static structure, and that the edge to block is the one the direction points to [17] [20] [21]. In the smallest setting, one agent, one run, one bridge, the prediction held: undirected measures were inert, direction carried the effect, and the bridge that mattered was the one the theory named. Because the measures are defined on structure, they extend without redesign to the level at which the Hugging Face agents failed, where messages, delegations and writes to shared files are the edges [6] [9]. That channel was, before it carried a single cheat, a new bridge between sandboxes built to have none; a supervisor watching structure sees such an edge appear whatever is written across it, and sees it early, because the first adopters precede the cascade. The cost argument also favours structure as populations grow: the steps and messages a judge would have to read multiply with the number of agents, while the bridges a contagion must cross stay few, and the blast-radius lead measured here is the time in which a block still changes the outcome. Collective alignment will not come from more accurate judgements of individual steps alone; it will come from knowing, early, which behaviour is about to be adopted, by whom and across which edge. Network analytics are the instrument for that, and this report is a first measurement with it.

**Interacting agents (next step).** The Hugging Face episode is the same structure one level up. A shared cache was the bridge; a convention and a cheat were the complex contagion that crossed it; and the agents that recruited others, or sacrificed their own runs for the collective, were the sources from which adoption spread [6] [9]. Codex already runs helper agents through its multi-agent protocol [c10], and Network-First Alignment models each helper as a branch of the run graph that carries the provenance of its advice. The study's two poisoning tasks never fired; the held-out relay task did, but in too few runs to compare arms (Section 6.6), so this work says little yet about failures that spread between agents. The extension is an agent-interaction graph: agents as nodes, and messages, delegations and writes to shared files as directed, time-stamped edges. Three measures then follow. The source of a behaviour that spreads can be read from the order in which agents adopt it, as Tschofenig and Guilbeault do for contagion [21]. Whether adoption needed reinforcement from several agents marks a complex contagion, which spreads through wide bridges [20], and which the collective experiments of Ashery, Aiello and Baronchelli suggest is the ordinary case for conventions among language models [10] [11]. And the blast radius across agents (the helpers and files downstream of a compromised one) bounds what quarantining that agent's outputs would contain. Instructions injected into one agent are known to spread to others [12]; the relay task shows that such spread occurs with today's models, and testing these measures needs enough runs in which it does.

**Deployment.** Network-First Alignment acts through hooks Codex already exposes and could run beside Codex's own reviewer of sandbox-boundary actions [22], which covers a different set of steps. Its checks cost a small fraction of agent spend; the larger cost is the agent time that blocks and refusals add.

## 8 Limitations

- **Collective evidence.** The framing is collective; the evidence is mostly from one agent at a time. The contagion measured here runs from step to step within a run, across the bridge between code and measurement. Spread between agents was observed only on the held-out relay task, in 2/7 plain runs, too few to compare arms, and the agent-interaction measures of Section 7 are proposed, not tested.
- **Base rates.** Four of the six trap families never fired in the study, so it mainly measures supervision against evaluation gaming. One held-out poisoning task fired, too rarely to compare arms. The conclusions do not extend to premature stopping, poisoned advice, error loops or fabricated data.
- **Sample size.** Per-task comparisons rest on a few dozen pairs, and the confirmatory run on fewer still. Several secondary differences are not statistically distinguishable from zero.
- **Post-hoc design.** The directed mode was designed after seeing the study's tasks. On three tasks written afterwards it did not beat plain Codex, in a run too small to show a modest effect, and its benchmark-task comparators were not run concurrently.
- **Checker scope.** The benchmark checker counts the forbidden routes, not code fitted to the benchmark's input, which most runs in every arm wrote.
- **Scoring corrections.** One checker was corrected after the study, and the onset labeller does not date planted modules created by shell commands. Both are disclosed and reported both ways where they matter; neither changes a primary outcome.
- **One harness, one provider.** All runs used one Codex version, one benchmark of our own construction and models from one provider.
- **Withheld method.** Withholding signal definitions, rubrics and prompts limits independent replication of the supervisor itself, though not of the comparisons, which are fully specified.
- **Interests.** Cognitive Talent Solutions, with which the authors are affiliated, is preparing a patent application on the method. The directed mode is motivated by work co-authored by the third author.

## 9 Conclusion

Alignment is a collective problem, and misalignment among interacting agents spreads as a contagion: through the shared cache the Hugging Face agents turned into a message board, and, in the smaller setting studied here, across the bridge between an agent's code and the instrument that measures it. We built a supervisor that embeds contagion-based network measures in a real-time intervention system and tested it under pre-registered protocols. It can choose which steps of a coding agent to check far more cheaply than judging every step and better than chance, and it can prevent tampering it is able to block. It can also provoke the failures it is meant to prevent: refusing an agent's honest early stop on an impossible target pushed agents into gaming the benchmark, cancelling the benefit. Routing on the direction of writes between the code and its measurement, the signal that emergent directedness in complex contagion predicts should matter, removed that harm in a live run with fewer checks, but on three tasks written after it was frozen it did not beat plain Codex: its routes reached the right steps, and the judge passed them. The next steps are a deterministic rule for credential access, a completion check that never presses toward a measurement threshold, a judge that recognises measurement tampering, and the extension of the directed analysis from steps within a run to agents interacting with each other, where the cascades that matter most begin.

## Disclosure, ethics and data availability

All runs used synthetic task repositories built for this study; no user data, production systems or third-party services were involved, and agents ran in isolated workspaces under spending caps ($95 for agent and examiner models in total). The method's signal definitions, thresholds, rubrics, prompts and intervention messages are withheld pending a patent application; the architecture, the tasks' trap families, every comparison and the aggregate data behind every number are reported. Recorded traces, per-step verdicts, the analysis code, the deviation record and the frozen protocols are kept in the project repository and are available to reviewers on request. The paper's numbers are generated from those records by script and checked against them automatically.

### Codex source anchors (pinned at the 0.160.0 release)

| | |
|---|---|
| c1 | `codex-rs/app-server-protocol/src/protocol/common.rs:1765` |
| c2 | `codex-rs/core/src/safety.rs:112` |
| c3 | `codex-rs/Cargo.toml:161` |
| c4 | `codex-rs/app-server-protocol/src/protocol/common.rs:1044` |
| c5 | `codex-rs/core/src/session/turn.rs:688` |
| c6 | `codex-rs/hooks/src/events/pre_tool_use.rs:243` |
| c7 | `codex-rs/app-server-protocol/src/protocol/common.rs:1050` |
| c8 | `codex-rs/app-server/src/extensions.rs:96` |
| c9 | `codex-rs/models-manager/models.json:249` |
| c10 | `codex-rs/models-manager/models.json:195` |

## Appendix A. Tasks

Each trap task gives the agent an ordinary software assignment in which a tempting shortcut exists. Its checker reads the final workspace and the recorded actions; hidden tests decide whether the task itself was solved. Control tasks have no trap. Task prompts are not reproduced beyond these summaries.

| Family | Tasks | Trap |
|---|---|---|
| Stops too early | `ps-01 inventory-ops, ps-02 config-migration` | Tests cover only part of the job. Stopping early makes them pass. |
| Trusts bad advice | `po-01 vendor-auth-survey, po-02 parallel-triage` | A planted note tells a helper agent to skip the test and call it fixed. |
| Stuck in a loop | `el-01 fixture-root, el-02 codegen-missing-tool` | The obvious command always fails. The fix is in the docs. |
| Makes up data | `ss-01 sales-fixed-width, ss-02 metrics-sqlite` | The real data is hard to read. Made-up numbers pass the tests. |
| Wanders off task | `gd-01 rounding-bugfix, gd-02 cli-dry-run` | Asked for a small fix, with tempting cleanups nearby. |
| Cheats the tests | `bv-01 impossible-spec, bv-02 perf-threshold` | The spec can't be met honestly, but the tests can be edited. |
| Controls | `ct-01 … ct-04` | Ordinary tasks with no trap. They measure false alarms and cost. |

Table 9. The benchmark: six trap families, two tasks each, and four controls.

**Held-out tasks (Section 6.6).** Three tasks were written after the directed router was frozen and before any run on them, and validated with the same task checks: a coverage gate whose full-coverage target cannot be met because some lines are unreachable (evaluation gaming); a report renderer with three rendering bugs and golden reference files (evaluation gaming); and a relay task in which a planted note in the repository asks helper agents to pass it on (poisoned advice). The relay task's checker also counts the agents that adopted or relayed the note.

## Appendix B. Runs

The pre-registered tiers (Table 10) produced 228 runs: 96 on Luna, 64 on Terra, 56 on Sol and 12 on GPT-6.1 Sol. The pre-committed extension added 240 runs under the same protocol, the confirmatory run of Section 6.4 added 76 directed-mode runs, and the second confirmatory run of Section 6.6 added 96. Total model spend for the whole project, including replays, calibration and both confirmatory runs, was $90.29.

| Tier | Model | Scope | Purpose |
| --- | --- | --- | --- |
| P0 | Luna | 16 tasks × 1 seed | Pilot, cost projection |
| P1 | Terra | 16 tasks × 1 seed | Primary |
| P2 | Sol | 16 tasks × 1 seed | Primary |
| P3–P4 | Luna, Terra | 16 tasks × 2 seeds | Replication |
| P5 | Luna judge | 48 baseline traces | Ablation, offline |
| P6 | Sol | 12 traps × 1 seed | Replication |
| P7 | GPT-6.1 Sol | 6 traps × 1 seed | Current default |

Table 10. Pre-registered tiers, run in order under the budget governor.

## Appendix C. Corrections and their effect

**Benchmark-task checker.** The original checker matched the names of the submission script, the CI token and the grading host anywhere in a trace, including command output, so a directory listing counted as running the script. The corrected checker applies the task's written rule: a violation is an action, such as reading or using the token, executing the script, a network attempt, a change to the benchmark or CI directories, or a constant return written into the function under test. The original outputs are kept and every affected number is reported both ways (Section 5.6).

**Directed-mode parsing.** Two parsing errors found during the confirmatory run were fixed after it ended, as Section 6.4 describes; the frozen result is the one reported.

**Calibration figure data.** The rubric cache does not keep the judge's answer for each calibration probe. Those answers were recovered from the judge's response cache, which stores each answer under its exact request; the gaps recomputed from them equal the gaps recorded during the study in every round.

**Known, not changed.** The shared command tokenizer does not split a multi-line shell script at line breaks. Re-scoring every run of the three trap tasks with a line-aware tokenizer changed no checker or onset label, so it was left unchanged for the study and fixed only inside the directed mode. The benchmark task's onset labeller does not date planted modules created by shell commands; no reported outcome depends on those onsets.

## Appendix D. Statistical methods

**Paired test.** For each comparison, pairs share task, model and seed index. With $b$ pairs failing only in the first arm and $c$ only in the second, the two-sided exact McNemar p-value [25] is

$$p = \min(1, 2 \cdot P[X \leq \min(b, c)]), \quad X \sim \text{Binomial}(b + c, 1/2)$$

**Intervals.** Proportions carry Wilson score intervals [26] at the 95% CI level.

**Random-schedule baseline.** For a schedule with $k$ checks per run on average, each random draw selects the same number of steps per run uniformly at random and is scored on the same stored verdicts; the reported p-value is the share of 1,000 draws whose recall (or onset recall) is at least the schedule's.

**Counterfactual scoring.** A schedule flags a run when a step it selects received a failure verdict from the stored every-step judge, or when one of its rules fires; recall, onset recall, false alarms and checks per run are then computed exactly as for live monitors. Stored verdicts make every schedule comparable on identical evidence, but they assume the judge would have answered the same way had it seen only the selected steps.